\documentclass[12pt,english]{article}
\usepackage[T1]{fontenc}
\usepackage[latin9]{inputenc}
\usepackage[letterpaper]{geometry}
\usepackage[active]{srcltx}
\usepackage{array}
\usepackage{rotating}
\usepackage{url}
\usepackage{multirow}
\usepackage{amsthm}
\usepackage{amsmath}
\usepackage{amssymb}
\usepackage{graphicx}
\usepackage{setspace}
\usepackage{fancybox,ascmac}
\usepackage{diagbox}
\usepackage{pifont}
\usepackage{enumitem}

\usepackage[authoryear]{natbib}
\PassOptionsToPackage{normalem}{ulem}
\usepackage{ulem}
\makeatletter

  \theoremstyle{remark}
  
  \theoremstyle{plain}
  \newtheorem{prop}{\protect\propositionname}
  \theoremstyle{definition}
  \newtheorem{defn}{\protect\definitionname}
  \theoremstyle{definition}

  \theoremstyle{plain}

  \theoremstyle{plain}

  \theoremstyle{plain}
  \newtheorem{thm}{\protect\theoremname}

  \theoremstyle{plain}
  \newtheorem{lem}{\protect\lemmaname}

  \theoremstyle{plain}
  \newtheorem{cor}{\protect\corollaryname}

  \theoremstyle{plain}

\usepackage{amsfonts}\usepackage{multicol}

\makeatother

\usepackage{babel}
  \providecommand{\conditionname}{Condition}
  \providecommand{\assumptionname}{Assumption}
  \providecommand{\definitionname}{Definition}
  \providecommand{\examplename}{Example}
  \providecommand{\lemmaname}{Lemma}
  \providecommand{\propositionname}{Proposition}
  \providecommand{\remarkname}{Remark}
  \providecommand{\theoremname}{Theorem}
  \providecommand{\corollaryname}{Corollary}
  \providecommand{\factname}{Fact}

\begin{document}
\title{Betweenness-based comparability and independence of irrelevant alternatives\thanks{I gratefully acknowledge JSPS KAKENHI Grant Number 22K13359. All remaining errors are my own.
}}

\author{Hidekazu Anno \thanks{School of Commerce, Meiji University,
1-1 Kanda-Surugadai, Chiyoda-ku, Tokyo 101-8301, Japan; e-mail: anno@meiji.ac.jp} }
\maketitle
\begin{abstract}

We study preference aggregation when agents compare social preferences using betweenness \citep{grandmont:78}. We introduce a new comparability condition, \textit{one-sided comparability}, and show that it alone implies Arrow's \textit{independence of irrelevant alternatives}. Building on Wilson's theorem, we characterize social welfare functions satisfying one-sided comparability and \textit{non-imposition}. We further establish that a social welfare function satisfies \textit{strong strategy-proofness} and non-imposition if and only if it is strongly dictatorial or null. Consequently, under non-imposition, one-sided comparability is equivalent to independence of irrelevant alternatives on the strict preference domain and to strong strategy-proofness on the weak preference domain.

\noindent \textit{Journal of Economic Literature} Classification Numbers: D71.

\end{abstract}


\section{Introduction\label{sec:intro}}

Strategy-proofness \citep{gibbard:73,satterthwaite:75} is a standard formulation of incentive compatibility and has been studied in a wide range of resource allocation problems. In preference aggregation, a central problem in social choice theory, strategy-proofness admits several formalizations. This poses the additional challenge of determining which to adopt and on what grounds.

The multiple formulations of strategy-proofness stem from two features of preference aggregation. First, a preference aggregation rule, or \textit{social welfare function} (SWF), assigns a social preference relation to each profile of individual preferences over alternatives. Since an agent's preferences over alternatives cannot directly compare these outcomes, such comparisons require choosing how to extend agents' preferences (Factor~1). Second, the extended preference relation may be incomplete, in which case the principle of strategy-proofness that ``no agent should be able to gain by misreporting'' leaves open how to treat deviations yielding outcomes incomparable with that of truthful reporting (Factor~2).

Betweenness \citep{grandmont:78} is a well-established criterion for assessing similarity between preference relations. Roughly speaking, a social preference relation $\succsim$ lies between agent $i$'s preference relation $R_i$ and another social preference relation  $\succsim'$ if it preserves every pairwise comparison on which $R_i$ and $\succsim'$ agree. In this case, $\succsim$ is at least as similar to $R_i$ as $\succsim'$ is, so agent $i$ could be regarded as weakly preferring $\succsim$ to $\succsim'$.\footnote{Kemeny distance provides an alternative method to compare social preference relations. Under this criterion, an agent prefers a social preference relation that disagrees with their own preference on fewer ordered pairs of alternatives.} \citet{bossert/sprumont:14} study strategy-proof preference aggregation using betweenness. We adopt their preference extension, resolving Factor~1. The extension is necessarily incomplete (Factor~2), yielding two natural formulations of strategy-proofness. \textit{Weak strategy-proofness} (WSP) rules out strictly profitable misreports and allows misreports to yield outcomes incomparable with that of truthful reporting. \textit{Strong strategy-proofness} (SSP) requires that the agent weakly prefer the outcome of truthful reporting to that of any misreport.

In this paper, we study the implications of betweenness-based comparability conditions requiring the outcomes of an SWF before and after any unilateral deviation to be comparable under the deviating agent's preferences. Such comparability is important for at least three reasons: (i) it enables an agent to assess each report change, facilitating a rational choice among possible reports; (ii) betweenness-based comparison captures unambiguous dominance between social preference relations\footnote{As noted by \citet{bossert/sprumont:14}, for strict individual and social preferences, one social preference relation is weakly preferred to another under the betweenness-based extension if and only if its top choice is weakly preferred to the other's in every nonempty subset. Our comparability conditions require such dominance across unilateral report changes.}; and (iii) comparability captures the gap between WSP and SSP. \textbf{Our main theorem establishes that one-sided comparability (O-COM), a comparability condition implied by SSP, alone implies Arrow's (\citeyear{arrow:63}) independence of irrelevant alternatives (IIA).} Combined with Wilson's (\citeyear{wilson:72}) theorem, this implies that O-COM and non-imposition (NI), a weak efficiency condition, admit only dictatorial, null, or inversely dictatorial SWFs (Corollary~\ref{cor:2}). Consequently, SSP and NI admit only dictatorial or null SWFs (Corollary~\ref{cor:3}). These results link two central concerns of social choice theory---strategy-proofness and independence---through O-COM. Under NI, the same condition characterizes IIA on the strict individual preference domain and SSP on the domain allowing individual indifference (Table~\ref{tab:relational_axioms} in Section~\ref{sec:discussions}).

Moreover, the impossibility result under SSP (Corollary~\ref{cor:3}) provides a theoretical rationale for the use of WSP by \citet{bossert/sprumont:14}.\footnote{Our result also supports the \textit{K-strategyproofness} approach of \citet{athanasoglou:16}. Strengthening WSP to SSP while maintaining betweenness is a natural first step toward narrowing the class of SWFs satisfying WSP. Under NI, SSP admits only dictatorial or null SWFs (Corollary~\ref{cor:3}), motivating intermediate requirements between WSP and SSP.} \medskip

\noindent \textbf{Related literature.} \citet{bossert/storcken:92} derive impossibility results under coalitional strategy-proofness and other axioms when agents use Kemeny-based comparisons. \citet{sato:15} derives Arrow's IIA from bounded response---at most one adjacent social swap for each adjacent individual swap---and any of several nonmanipulability conditions. \citet{athanasoglou:16} applies two Kemeny-based criteria, K-strategyproofness and K-efficiency, to the three classes of WSP SWFs studied by \citet{bossert/sprumont:14}. \citet{athanasoglou:19} examines the joint implications of efficiency and solidarity axioms under WSP. \citet{athanasoglou/bonkoungou/ehlers:25} examine the compatibility and trade-off between anonymity and neutrality under K-strategyproofness. We retain the betweenness-based extension and derive IIA from O-COM alone, yielding general impossibility results under NI. \medskip

Sections 2--5 cover the model, main results, relationships between O-COM and other relational axioms, and conclusion, respectively. All proofs are provided in the Appendix.


\section{Model\label{section:model}}

Let $N:=\{1, \ldots, n\}$ be the set of agents with $2 \leq n < +\infty$. Let $X$ be the set of alternatives with $3 \leq |X| < +\infty$. Let $\mathcal{R}$ be the set of complete and transitive binary relations on $X$, and let $\mathcal{P}$ be the set of anti-symmetric relations in $\mathcal{R}$.\footnote{A binary relation $R_i$ on $X$ is complete \textit{if} for any $x,y \in X$, $x\mathrel{R_i}y$ or $y\mathrel{R_i}x$; transitive \textit{if} for any $x,y,z \in X$, $x\mathrel{R_i}y$ and $y\mathrel{R_i}z$ imply $x\mathrel{R_i}z$; anti-symmetric \textit{if} for any $x,y \in X$, $x\mathrel{R_i}y$ and $y\mathrel{R_i}x$ imply $x=y$.} We denote agent $i$'s preferences by symbols such as $R_i$, $R'_i$, and $R''_i$, and social preferences by symbols such as $\succsim$, $\succsim'$, and $\succsim^{\ast}$. Let $P_i$ and $I_i$ (resp. $\succ$ and $\sim$) denote the asymmetric and symmetric parts of $R_i \in \mathcal{R}$ (resp. ${\succsim} \in \mathcal{R}$). For $R_i \in \mathcal{R}$, define its inverse $R_i^{-1}$ by $x \mathrel{R_i^{-1}} y$ \textit{if and only if} $y \mathrel{R_i} x$, for all $x,y \in X$. Let $\mathcal{D}$ be the preference domain. We assume that $\mathcal{D}=\mathcal{R}$ or $\mathcal{D}=\mathcal{P}$. Each element $R \in \mathcal{D}^N$ is called a profile. For each profile $R \in \mathcal{D}^N$ and each $R'_i \in \mathcal{D}$, let $(R'_i, R_{-i})$ be the profile obtained from $R$ by replacing $R_i$ with $R'_i$.

\begin{defn}[Betweenness]\footnote{We employ the betweenness concept in \citet{bossert/sprumont:14}. Grandmont's (1978) version differs subtly by replacing $x\mathrel{R_i}y$ in the second condition's conclusion with $x\mathrel{P_i}y$. Since BS-betweenness is coarser than G-betweenness, our comparability axioms defined in Section~\ref{sec:results} are weaker than their G-betweenness counterparts. Thus, Theorem~\ref{thm:1} and the necessity parts of Corollaries~\ref{cor:1}--\ref{cor:3} remain true when the corresponding axioms are formulated using G-betweenness.} 
For any $R_i, R'_i, R''_i \in \mathcal{R}$, a preference relation $R_i$ is between $R'_i$ and $R''_i$ \textit{if}, for all $x,y\in X$, (i) if $x\mathrel{P_i'}y$ and $x\mathrel{P_i''}y$, then $x\mathrel{P_i}y$; (ii) if $[x\mathrel{P_i'}y$ and $x\mathrel{I_i''}y]$ or $[x\mathrel{I_i'}y$ and $x\mathrel{P_i''}y]$, then $x\mathrel{R_i}y$; and (iii) if $x\mathrel{I_i'}y$ and $x\mathrel{I_i''}y$, then $x\mathrel{I_i}y$. Let $[R_i',R_i'']$ denote the set of preference relations between $R'_i$ and $R''_i$. 
\end{defn}


For each $R_i \in \mathcal{D}$, define agent $i$'s extended preference $\overline{R}_i$ on $\mathcal{R}$ by ${\succsim} \mathrel{\overline{R}_i} {\succsim'}$ if and only if ${\succsim} \in [{R_i},{\succsim'}]$, interpreted as ${\succsim}$ being at least as similar to $R_i$ as ${\succsim'}$. Note that $\overline{R}_i$ is reflexive, transitive, and anti-symmetric, but incomplete.

A social welfare function (SWF) is a function $\varphi: \mathcal{D}^N \rightarrow \mathcal{R}$.\footnote{As in \citet{bossert/sprumont:14}, we allow social indifference even when individual preferences are strict. We also consider the full domain of weak individual preferences. Throughout, restricting the codomain means considering $\varphi:\mathcal{D}^N \rightarrow \mathcal{D}$, excluding the case $\varphi: \mathcal{R}^N \rightarrow \mathcal{P}$. All of our results remain valid under this restriction, subject to minor simplifications in some of the statements.} An agent $i \in N$ is a \textbf{dictator} (resp. an \textbf{inverse dictator}) of $\varphi$ \textit{if}, for every $R \in \mathcal{D}^N$ and all $x,y \in X$, $x \mathrel{P_i} y$ implies $x \mathrel{\succ} y$ (resp. $y \mathrel{\succ} x$), where ${\succsim} = \varphi(R)$. An agent $i \in N$ is a \textbf{strong dictator} (resp. a \textbf{strong inverse dictator}) of $\varphi$ \textit{if} for all $R \in \mathcal{D}^N$, $\varphi(R)=R_i$ (resp. $\varphi(R)=R_i^{-1}$). An SWF is \textbf{dictatorial}, \textbf{inversely dictatorial}, \textbf{strongly dictatorial}, or \textbf{strongly inversely dictatorial} \textit{if} it has a dictator, inverse dictator, strong dictator, or strong inverse dictator, respectively. An SWF is \textbf{null} \textit{if} it always selects the complete indifference relation.


\section{Main Result\label{sec:results}}


The main focus of this paper is to investigate the implications of betweenness-based comparability conditions. \medskip

\noindent\textbf{Comparability (COM)}: For any $i \in N$, any $R_{-i} \in \mathcal{D}^{N \backslash \{i\}}$ and any $R_i, R'_i \in \mathcal{D}$, $\varphi(R_i, R_{-i}) \mathrel{\overline{R}_i} \varphi(R'_i, R_{-i}) \text{ or } \varphi(R'_i, R_{-i}) \mathrel{\overline{R}_i} \varphi(R_i, R_{-i})$. \medskip

COM and its stronger variants allow each agent to compare the outcomes before and after a unilateral report change. They also capture the gap between the following two formulations of strategy-proofness. \medskip

\noindent\textbf{Strong strategy-proofness (SSP)}: For any $R \in \mathcal{D}^N$, any $i \in N$ and any $R'_i \in \mathcal{D}$, $\varphi(R) \mathrel{\overline{R}_i} \varphi(R'_i, R_{-i})$. \medskip

\noindent\textbf{Weak strategy-proofness (WSP)}: For any $R \in \mathcal{D}^N$ and any $i \in N$, there exists no $R'_i \in \mathcal{D}$ such that $\varphi(R'_i, R_{-i}) \mathrel{\overline{P}_i} \varphi(R)$, where $\overline{P}_i$ denotes the asymmetric part of $\overline{R}_i$. \medskip

SSP is equivalent to WSP together with COM. \citet{bossert/sprumont:14} identify three classes of WSP SWFs.\footnote{WSP and SSP are equally natural formulations of \textit{strategy-proofness}. \citet{bossert/sprumont:14} use this adjective-free term for WSP, and \citet{bogomolnaia/moulin:01} for the SSP analogue in their probabilistic assignment model, where first-order stochastic dominance induces incomplete preferences over probabilistic assignments. We use the adjectives \textit{weak} and \textit{strong} to distinguish the two notions.} As shown later, strengthening WSP to SSP sharply narrows the class of admissible SWFs under a weak efficiency axiom. To explain this difference, we introduce a strengthening of COM implied by SSP. We first distinguish two directions of comparison. Fix $i\in N$ and $R_{-i}\in\mathcal{D}^{N\setminus\{i\}}$. The single-agent SWF $\varphi(\cdot,R_{-i})$ is ascending \textit{if} $\varphi(R_i',R_{-i})\mathrel{\overline{R}_i}\varphi(R_i,R_{-i})$ for all $R_i,R_i'\in\mathcal{D}$. It is descending \textit{if} $\varphi(R_i,R_{-i})\mathrel{\overline{R}_i}\varphi(R_i',R_{-i})$ for all $R_i,R_i'\in\mathcal{D}$. \medskip

\noindent\textbf{One-sided comparability (O-COM)}: For any $i \in N$ and any $R_{-i} \in \mathcal{D}^{N \setminus \{i\}}$, $\varphi(\cdot,R_{-i})$ is ascending or descending. \medskip

\noindent Unlike COM, O-COM requires a uniform direction of comparison for each induced single-agent SWF $\varphi(\cdot,R_{-i})$; the direction may depend on $(i,R_{-i})$.

Independence of irrelevant alternatives (IIA) plays a central role in \citeauthor{arrow:63}'s (\citeyear{arrow:63}) dictatorship theorem, a foundational result in the theory of preference aggregation.\medskip

\noindent\textbf{Independence of irrelevant alternatives (IIA)}: For any $R, R' \in \mathcal{D}^N$ and any $x,y \in X$, if $R_i\big|_{\{x,y\}} = R'_i\big|_{\{x,y\}}$ for all $i \in N$, then $\varphi(R)\big|_{\{x,y\}} = \varphi(R')\big|_{\{x,y\}}$. \medskip

The following is the main result of this paper.

\begin{thm}\label{thm:1}
O-COM implies IIA. 
\end{thm}

Together with the lemma below, Theorem~\ref{thm:1} yields several corollaries.

\begin{lem}\label{lem:1}
(i) Every dictatorial SWF satisfying COM is strongly dictatorial.
(ii) Every inversely dictatorial SWF satisfying COM is strongly inversely dictatorial.
\end{lem}

An SWF $\varphi$ satisfies weak Pareto (WP) \textit{if}, for any $R \in \mathcal{D}^N$ and any $x,y \in X$, $x \mathrel{\succ} y$ whenever $x \mathrel{P_i} y$ for all $i \in N$, where ${\succsim} = \varphi(R)$. \citeauthor{arrow:63}'s (\citeyear{arrow:63}) dictatorship theorem states that every SWF satisfying IIA and WP is dictatorial.

\begin{cor}\label{cor:1}
An SWF $\varphi$ satisfies O-COM and WP if and only if it is strongly dictatorial.\footnote{Arrow's theorem for SWFs of the form $\varphi:\mathcal{P}^N \rightarrow \mathcal{R}$ follows directly from its standard formulation for SWFs on $\mathcal{R}^N$: extending $\varphi$ to $\mathcal{R}^N$ by breaking ties in agents' preferences according to a fixed linear order preserves IIA and WP. Corollary~\ref{cor:1} also holds when the codomain is restricted to $\mathcal{D}$.}
\end{cor}

Non-imposition (NI) is a weak efficiency axiom that rules out fixing a strict social preference between any pair of alternatives a priori: for all $x,y\in X$, there exists $R\in\mathcal{D}^N$ such that $x\mathrel{\varphi(R)}y$. \citet{wilson:72} establishes that every SWF satisfying IIA and NI is dictatorial, null, or inversely dictatorial.\footnote{Wilson's~(\citeyear{wilson:72}) theorem also follows from a result in \citet{malawski/zhou:94} combined with Arrow's theorem. \citet{cato:12} proves related results under various rationality assumptions.}

\begin{cor}\label{cor:2}
An SWF $\varphi$ satisfies O-COM and NI if and only if it is
(i) strongly dictatorial, null, or strongly inversely dictatorial when $\mathcal D=\mathcal P$;\footnote{Since the tie-breaking extension used for Arrow's theorem preserves NI, Wilson's theorem for SWFs from $\mathcal{P}^N$ to $\mathcal{R}$ also holds. Restricting the codomain to $\mathcal{D}$ excludes the null case.} 
(ii) strongly dictatorial or null when $\mathcal D=\mathcal R$.\footnote{Strong inverse dictatorship violates O-COM when $\mathcal{D}=\mathcal{R}$. A proof is given in the Appendix.}
\end{cor}

Since SSP implies O-COM and excludes strong inverse dictatorship, Corollary~\ref{cor:2} yields the following result.

\begin{cor}\label{cor:3}
An SWF $\varphi$ satisfies SSP and NI if and only if it is strongly dictatorial or null.\footnote{Note that strengthening NI to WP eliminates the null case. Here again, the codomain restriction also excludes the null case.}
\end{cor}

Corollary~\ref{cor:3} provides theoretical support for both the WSP approach of \citet{bossert/sprumont:14} and its refinement by \citet{athanasoglou:16} through Kemeny-based K-strategyproofness. We establish a clear-cut general impossibility theorem while retaining the original betweenness-based preference extension: under NI, strengthening WSP to SSP by adding COM leaves only strong dictatorship or universal indifference.


\section{Discussion}\label{sec:discussions}

Corollaries~\ref{cor:2} and~\ref{cor:3} clarify the relationship between SSP and IIA through O-COM, connecting two central concerns of social choice theory, as summarized in Table~\ref{tab:relational_axioms}. In general, SSP implies O-COM, which in turn implies IIA. Under NI, O-COM is equivalent to IIA when $\mathcal D=\mathcal P$ and to SSP when $\mathcal D=\mathcal R$.

\begin{table}[!t]
\centering
\caption{Logical relations among relational axioms under NI \strut}\label{tab:relational_axioms}
\renewcommand{\arraystretch}{1.2}
\begin{tabular}{cc}
\hline
Domain & Logical relationship \\
\hline
$\mathcal{D}=\mathcal{P}$
& $\mathrm{SSP} \Longrightarrow\text{O-COM}\Longleftrightarrow\mathrm{IIA}$ \\
$\mathcal{D}=\mathcal{R}$
& $\mathrm{SSP} \Longleftrightarrow\text{O-COM}\Longrightarrow\mathrm{IIA}$ \\
\hline
\end{tabular}
\end{table}

Proposition~\ref{prop:1} examines the converse of Theorem~\ref{thm:1} without imposing NI.

\begin{prop}\label{prop:1}
(i) If $\mathcal{D}=\mathcal{P}$ and $|X|=3$, O-COM is equivalent to IIA. 
(ii) If $\mathcal{D}=\mathcal{R}$, IIA does not imply O-COM. 
(iii) If $|X|\geq 4$, IIA does not imply O-COM.
\end{prop}

COM is the most direct formulation of the concept of comparability. Proposition~\ref{prop:2} shows that it does not imply IIA even under NI.

\begin{prop}\label{prop:2}
The combination of COM and NI does not imply IIA.
\end{prop}


\section{Conclusion\label{sec:conclusion}}

We have introduced O-COM and shown that it implies IIA. Combined with Wilson's theorem, this result yields a domain-dependent characterization of strongly dictatorial, null, and strongly inversely dictatorial SWFs in terms of O-COM and NI. This characterization in turn implies that SSP and NI admit only strongly dictatorial or null SWFs. Consequently, under NI, O-COM is equivalent to IIA on the strict preference domain and to SSP on the weak preference domain.


\appendix

\section*{Appendix: Proofs\label{subsection:appendix}}

\begin{proof}[Proof of Theorem \ref{thm:1}]
Suppose to the contrary that $\varphi$ satisfies O-COM but violates IIA. Then, there exist $R,R' \in \mathcal{D}^N$ and $x,y \in X$ such that $R_i\big|_{\{x,y\}} = R'_i\big|_{\{x,y\}}$ for all $i \in N$, and $\varphi(R)\big|_{\{x,y\}} \not= \varphi(R')\big|_{\{x,y\}}$. Without loss of generality, we may assume that there exists $i \in N$ such that $R_{-i} = R'_{-i}$.\footnote{By changing agents' reports one at a time from $R$ to $R'$, we may choose the violating profiles to differ only in the report of a single agent~$i$.} Thus, $R'= (R'_i, R_{-i})$. Hereafter, let ${\succsim} := \varphi(R_i, R_{-i})$ and ${\succsim'} := \varphi(R'_i, R_{-i})$. Assume, without loss of generality, that $x \mathrel{\succsim}  y$ and $y \mathrel{\succ'} x$. 

If $\varphi(\cdot,R_{-i})$ is descending, ${\succsim} \mathrel{\overline{R}_i} {\succsim'}$ and ${\succsim'} \mathrel{\overline{R}_i'} {\succsim}$. By betweenness, $x\mathrel{R_i}y$ and $y\mathrel{P_i'}x$, respectively. If it is ascending, ${\succsim'} \mathrel{\overline{R}_i} {\succsim}$ and ${\succsim} \mathrel{\overline{R}_i'} {\succsim'}$. By betweenness, $y\mathrel{P_i}x$ and $x\mathrel{R_i'}y$, respectively. 
Both cases contradict the assumption that $R_i\big|_{\{x,y\}} = R'_i\big|_{\{x,y\}}$. 
\end{proof}


\begin{proof}[Proof of Lemma \ref{lem:1}]
 (i) Suppose to the contrary that a dictator $i$ is not a strong dictator. That is, there exist $R \in \mathcal{D}^N$ and $x,y \in X$ such that $x\mathrel{I_i}y$ and $x\mathrel{\succ}y$, where ${\succsim} = \varphi(R)$. Let $R'_i \in \mathcal{P}$ be such that $y \mathrel{P'_i} x$. Let ${\succsim'} := \varphi(R'_i, R_{-i})$. Since agent $i$ is a dictator, $y\mathrel{\succ'}x$. Since $\varphi$ satisfies COM, ${\succsim} \mathrel{\overline{R}_i} {\succsim'}$ or ${\succsim'} \mathrel{\overline{R}_i} {\succsim}$, a contradiction. The proof of (ii) is analogous. 
\end{proof}


Corollaries~\ref{cor:1}, \ref{cor:2}(i), and~\ref{cor:3} follow directly from Theorem~\ref{thm:1} and Lemma~\ref{lem:1}, together with Arrow's and Wilson's theorems. Thus, we omit their proofs.

\begin{proof}[Proof of Corollary \ref{cor:2}(ii)]
Suppose that $\mathcal{D}=\mathcal{R}$. It suffices to show that strong inverse dictatorship does not satisfy O-COM. Let $i \in N$ be a strong inverse dictator of $\varphi$ and fix $R_{-i}\in\mathcal{R}^{N\setminus\{i\}}$ arbitrarily. Let $R_i^0$ be the complete indifference relation and choose $R_i \in \mathcal{P}$. Then, $\varphi(R_i^0,R_{-i})=R_i^{0}$ and $\varphi(R_i,R_{-i})=R_i^{-1}$. Thus, if $\varphi(\cdot,R_{-i})$ is descending, $R_i^{-1}\mathrel{\overline{R}_i}R_i^0$; if ascending, $R_i^{-1}\mathrel{\overline{R}_i^0}R_i^0$. Both contradict betweenness. Hence, $\varphi$ violates O-COM. 
\end{proof}


\begin{proof}[Proof of Proposition \ref{prop:1} (i)]
Let $\varphi$ satisfy IIA. We show the conclusion in two steps. 
\begin{description}[leftmargin=1.5em]
	\item[\textbf{Step 1}]: $\varphi$ satisfies COM. 
	
	Suppose to the contrary that there are $i \in N$, $R_{-i} \in \mathcal{P}^{N \setminus \{i\}}$, and $R_i, R'_i \in \mathcal{P}$ such that ${\succsim} \not\in [R_i,\succsim']$ and ${\succsim'} \not\in [R_i,\succsim]$, where ${\succsim} := \varphi(R_i,R_{-i})$ and ${\succsim'} := \varphi(R'_i,R_{-i})$. Then, 
	\begin{align*}
	    \left\{
	    \begin{aligned}
	        & \exists a,b \in X \text{ s.t. } a\mathrel{P_i}b \text{ and } a\mathrel{\succ'}b \text{ and } b\mathrel{\succsim}a, \text{ or } && \text{(A)} \\
	        & \exists a,b \in X \text{ s.t. } a\mathrel{P_i}b \text{ and } a\mathrel{\sim'} b \text{ and } b\mathrel{\succ}a,                && \text{(A)'}
	    \end{aligned}
	    \right.
	\end{align*}
and 
	\begin{align*}
	    \left\{
	    \begin{aligned}
	        & \exists c,d \in X \text{ s.t. } c\mathrel{P_i}d \text{ and } c\mathrel{\succ}d \text{ and } d\mathrel{\succsim'}c, \text{ or } && \text{(B)} \\
	        & \exists c,d \in X \text{ s.t. } c\mathrel{P_i}d \text{ and } c\mathrel{\sim} d \text{ and } d\mathrel{\succ'}c.                && \text{(B)'}
	    \end{aligned}
	    \right.
	\end{align*}	
	Note that $\{a,b\} \not= \{c,d\}$. Since $|X| =3$, $\{a,b\}$ and $\{c,d\}$ have a unique common element. 
	
		\begin{description}[leftmargin=1.5em]
		\item[\textbf{Case 1.A}]: Assume that $a=d$. Let $x:=c, y:=a(=d)$ and $z:=b$. Then, for all combinations (A)(B), (A)(B)', (A)'(B) and (A)'(B)', we have $x\mathrel{P_i}y\mathrel{P_i}z$, $[x\mathrel{\succsim}y \text{ and } z\mathrel{\succsim}y]$, and $[y\mathrel{\succsim'}x \text{ and } y\mathrel{\succsim'}z]$. Since ${\succsim}\big|_{\{x,y\}} \not= {\succsim'}\big|_{\{x,y\}}$ and ${\succsim}\big|_{\{y,z\}} \not= {\succsim'}\big|_{\{y,z\}}$, by IIA, $y\mathrel{P'_i}x$ and $z\mathrel{P'_i}y$. 
				
				\begin{description}[leftmargin=1.5em]
				\item[\textbf{Case 1.A.1}]: Assume that $x\mathrel{\succ}z$. Let $R''_i \in \mathcal{P}$ be such that $y\mathrel{P''_i}x\mathrel{P''_i}z$. Let ${\succsim''} := \varphi(R''_i,R_{-i})$. By IIA, $z\mathrel{\succsim''}y$ ($\because$ $z\mathrel{\succsim}y$), $y\mathrel{\succsim''}x$ ($\because$ $y\mathrel{\succsim'}x$), and $x\mathrel{\succ''}z$ ($\because$ $x\mathrel{\succ}z$). The transitivity of $\succsim''$ leads to a contradiction. 
				\end{description}

				\begin{description}[leftmargin=1.5em]
				\item[\textbf{Case 1.A.2}]: Assume that $z\mathrel{\succsim}x$. Let $R''_i \in \mathcal{P}$ be such that $x\mathrel{P''_i}z\mathrel{P''_i}y$. Let ${\succsim''} := \varphi(R''_i,R_{-i})$. By IIA, $z\mathrel{\succsim''}x$ ($\because$ $z\mathrel{\succsim}x$), $x\mathrel{\succsim''}y$ ($\because$ $x\mathrel{\succsim}y$), and $y\mathrel{\succsim''}z$ ($\because$ $y\mathrel{\succsim'}z$). Thus, $x \mathrel{\sim''} y \mathrel{\sim''} z$. 
				
				\noindent\hspace*{1em} Since $z\mathrel{\sim}x$ ($\because$ $z\mathrel{\sim''}x$) and $x\mathrel{\sim}y$ ($\because$ $x\mathrel{\sim''}y$), we have $y \mathrel{\sim} z$. Moreover, $y\mathrel{\sim'}z$ ($\because$ $y\mathrel{\sim''}z$). Thus, ${\succsim}\big|_{\{y,z\}} = {\succsim'}\big|_{\{y,z\}}$, a contradiction. 
				\end{description}
				
		\end{description}

		\begin{description}[leftmargin=1.5em]
		\item[\textbf{Case 1.B}]: Assume that $a=c$. Let $x := a(=c), y := b$ and $z := d$. Then, $x\mathrel{P_i}y$ and $x\mathrel{P_i}z$ ($\therefore$ $x\mathrel{P_i}y\mathrel{P_i}z$ or $x\mathrel{P_i}z\mathrel{P_i}y$). For all combinations (A)(B), (A)(B)', (A)'(B) and (A)'(B)', $[y\mathrel{\succsim}x \text{ and } x\mathrel{\succsim}z]$, and $[z\mathrel{\succsim'}x \text{ and } x\mathrel{\succsim'}y]$. Thus, $y\mathrel{\succsim}x \mathrel{\succsim}z$ and $z\mathrel{\succsim'}x \mathrel{\succsim'}y$. Since ${\succsim}\big|_{\{x,y\}} \not= {\succsim'}\big|_{\{x,y\}}$ and ${\succsim}\big|_{\{x,z\}} \not= {\succsim'}\big|_{\{x,z\}}$, by IIA, $y\mathrel{P'_i}x$ and $z\mathrel{P'_i}x$. 
				
				\noindent\hspace*{1em} Let $R''_i \in \mathcal{P}$ be such that $y\mathrel{P''_i}x$, $z\mathrel{P''_i}x$ and $R''_i\big|_{\{y,z\}} = R_i\big|_{\{y,z\}}$. Let ${\succsim''} := \varphi(R''_i, R_{-i})$. By IIA, $x\mathrel{\succsim''}y$ ($\because$ $x\mathrel{\succsim'}y$), $z\mathrel{\succsim''}x$ ($\because$ $z\mathrel{\succsim'}x$), and $y\mathrel{\succsim''}z$ ($\because$ $y\mathrel{\succsim}z$). By the transitivity of $\succsim''$, we have $x \mathrel{\sim''} y \mathrel{\sim''} z$. 
				
				\noindent\hspace*{1em} By IIA, we have $x \mathrel{\sim'} y$ ($\because$ $x \mathrel{\sim''} y$). Also, by IIA, $y \mathrel{\sim}z$ ($\because$ $y \mathrel{\sim''}z$). Thus, $y\mathrel{\succsim}x \mathrel{\succsim}z$ implies $x \mathrel{\sim}y\mathrel{\sim}z$, contradicting ${\succsim}\big|_{\{x,y\}} \not= {\succsim'}\big|_{\{x,y\}}$. 
				\end{description}

The cases $b=c$ and $b=d$ are treated analogously. 
\end{description}

\begin{description}[leftmargin=1.5em]
	\item[\textbf{Step 2}]: $\varphi$ satisfies O-COM. 
	
	Fix $i \in N, R_{-i} \in \mathcal{P}^{N \setminus \{i\}}$, and $R_i^{\ast} \in \mathcal{P}$ arbitrarily. By Step~1, $\varphi$ satisfies COM. Hence, $\varphi(R_i^{\ast},R_{-i}) \mathrel{\overline{R}_i^{\ast}} \varphi(R_i^{\ast-1},R_{-i})$ or $\varphi(R_i^{\ast-1},R_{-i}) \mathrel{\overline{R}_i^{\ast}} \varphi(R_i^{\ast},R_{-i})$. We claim that $\varphi(\cdot,R_{-i})$ is descending if the first comparison holds and ascending if the second holds. It suffices to prove the former implication, since the latter follows analogously. In the sequel, assume that $\varphi(R_i^{\ast},R_{-i}) \mathrel{\overline{R}_i^{\ast}} \varphi(R_i^{\ast-1},R_{-i})$. Let ${\succsim^{\ast}} := \varphi(R_i^{\ast},R_{-i})$ and ${\succsim^{\ast\ast}} := \varphi(R_i^{\ast-1},R_{-i})$. 
	
	\noindent\hspace*{1em} Suppose to the contrary that $\varphi(\cdot,R_{-i})$ is not descending. Then, there exist $R_i, R'_i \in \mathcal{P}$ such that ${\succsim}\notin[R_i,\succsim']$, where ${\succsim} := \varphi(R_i,R_{-i})$ and ${\succsim'} := \varphi(R_i',R_{-i})$. By the definition of betweenness, there exist $x,y \in X$ such that $x \mathrel{P_i} y$, $x \mathrel{\succsim'} y$, $y \mathrel{\succsim} x$, and ${\succsim\big|_{\{x,y\}}} \not= {\succsim'\big|_{\{x,y\}}}$. IIA then implies $y\mathrel{P_i'}x$.

%
		\begin{description}[leftmargin=1.5em]
		\item[\textbf{Case 2.A}]: Assume that $x \mathrel{P^{\ast}_i} y$. Since $R_i^{\ast}\big|_{\{x,y\}} = R_i\big|_{\{x,y\}}$ and $R_i^{\ast-1}\big|_{\{x,y\}} = R'_i\big|_{\{x,y\}}$, by IIA, we have ${\succsim^{\ast}}\big|_{\{x,y\}} = {\succsim}\big|_{\{x,y\}}$ and ${\succsim^{\ast\ast}}\big|_{\{x,y\}} = {\succsim'}\big|_{\{x,y\}}$. Since $x\mathrel{P_i^{\ast}}y$, the betweenness condition ${\succsim^{\ast}}\in[R_i^{\ast},\succsim^{\ast\ast}]$ gives $[y \mathrel{\succsim^{\ast}} x \Rightarrow y \mathrel{\succsim^{\ast\ast}} x]$ and $[y \mathrel{\succ^{\ast}} x \Rightarrow y \mathrel{\succ^{\ast\ast}} x]$. Thus, we have $[y \mathrel{\succsim} x \Rightarrow y \mathrel{\succsim'} x]$ and $[y \mathrel{\succ} x \Rightarrow y \mathrel{\succ'} x]$. These implications yield $x\mathrel{\sim}y$ and $x\mathrel{\sim'}y$, a contradiction.
		
		\end{description}
		\begin{description}[leftmargin=1.5em]
		\item[\textbf{Case 2.B}]: Assume that $y \mathrel{P^{\ast}_i} x$. The argument in Case 2.A applies analogously. \qedhere
		\end{description}
\end{description}
\end{proof}


\begin{proof}[Proof of Proposition \ref{prop:1} (ii)]
Choose $R_1^\ast\in\mathcal{P}$ and let $R_1^{\ast\ast}$ be the complete indifference relation. Define an SWF $\varphi$ as follows: For each profile $R\in\mathcal{D}^N$, let $\varphi(R)$ be the strict ordering obtained by breaking ties in $R_1$ according to $R_1^{\ast}$. The rule satisfies IIA because the social comparison of any pair of alternatives depends only on agent~$1$'s comparison of that pair and the fixed tie-breaker. On the other hand, for any $R_{-1} \in \mathcal{D}^{N \setminus \{1\}}$, $\varphi(R_1^{\ast\ast},R_{-1}) = R_1^{\ast}$ and $\varphi(R_1^{\ast-1},R_{-1}) = R_1^{\ast-1}$. These social preferences rank each pair of alternatives in the opposite direction. Since $R_1^{\ast\ast}$ is the complete indifference relation, neither relation lies between $R_1^{\ast\ast}$ and the other. Thus, they are incomparable under $\overline{R}_1^{\ast\ast}$, a violation of COM. 
\end{proof}


\begin{proof}[Proof of Proposition \ref{prop:1} (iii)]
Without loss of generality, let $X=\{x,y,z,w\}$ and $N=\{1,2\}$.\footnote{The construction extends to larger sets by ignoring additional agents and ranking all additional alternatives below $x,y,z,w$ in a fixed order.} Define $\varphi(R_1,R_2)$ as the strict ranking that places both $x$ and $y$ above both $z$ and $w$. It ranks $x$ above $y$ if and only if $x\mathrel{P_1}y$ and $y\mathrel{P_2}x$, and $z$ above $w$ if and only if $w\mathrel{P_1}z$ and $z\mathrel{P_2}w$. 

The SWF satisfies IIA by construction. On the other hand, fix $R_2 \in \mathcal{P}$ such that $y\mathrel{P_2} x \mathrel{P_2} z \mathrel{P_2}w$, and choose $R_1,R'_1 \in \mathcal{P}$ such that $x\mathrel{P_1} y \mathrel{P_1} z \mathrel{P_1}w$ and $y\mathrel{P'_1} x \mathrel{P'_1} w \mathrel{P'_1}z$. Let $\succsim:=\varphi(R_1,R_2)$ and $\succsim':=\varphi(R_1',R_2)$. Then, $x\mathrel{\succ}y\mathrel{\succ}w\mathrel{\succ}z$ and $y\mathrel{\succ'}x\mathrel{\succ'}z\mathrel{\succ'}w$. These social preference relations are incomparable under $\overline{R}_1$, a violation of COM. 
\end{proof}


\begin{proof}[Proof of Proposition \ref{prop:2}]
Let $X=\{x_1,x_2,\ldots,x_m\}$. Let $R_1^{\ast} \in \mathcal{P}$ be such that $x_1 \mathrel{P_1^{\ast}} x_2 \mathrel{P_1^{\ast}} \ldots \mathrel{P_1^{\ast}} x_m$. Define an SWF $\varphi$ as follows: for each $R \in \mathcal{D}^N$, let $\varphi(R)$ equal $R_1^{\ast-1}$ if $R_1=R_1^\ast$, $R_1^\ast$ if $R_1=R_1^{\ast-1}$, and $R_1$ otherwise. \medskip

\noindent\textbf{Claim 1}. $\varphi$ satisfies COM and NI.\medskip

\noindent \textit{Proof of Claim 1}: For each $i\ne1$, the value of $\varphi$ is invariant under unilateral changes in agent~$i$'s report. When agent~$1$ reports $R_1$, the selected social preference is either the best or the worst under $\overline{R}_1$ and is therefore comparable with every other outcome. Thus, $\varphi$ satisfies COM. Note that for any $R_{-1} \in \mathcal{D}^{N \setminus \{1\}}$, $\varphi(R_1^{\ast},R_{-1})=R_1^{\ast-1}$ and $\varphi(R_1^{\ast-1},R_{-1})=R_1^{\ast}$, establishing that $\varphi$ satisfies NI. \medskip

\noindent\textbf{Claim 2}. $\varphi$ does not satisfy IIA.\medskip

\noindent\textit{Proof of Claim 2}: Let $R_1 \in \mathcal{D}$ be such that $x_m \mathrel{P_1} x_1 \mathrel{P_1} x_2 \mathrel{P_1} \ldots \mathrel{P_1} x_{m-1}$. Then, we have $\varphi(R_1,R_{-1})=R_1$ and $\varphi(R_1^{\ast},R_{-1})=R_1^{\ast-1}$ for any fixed $R_{-1} \in \mathcal{D}^{N \setminus \{1\}}$. Thus, $R_1\big|_{\{x_1,x_2\}} = R_1^{\ast}\big|_{\{x_1,x_2\}}$ and $\varphi(R_1,R_{-1})\big|_{\{x_1,x_2\}} \not= \varphi(R_1^{\ast},R_{-1})\big|_{\{x_1,x_2\}}$. Hence, $\varphi$ violates IIA. 
\end{proof}


\noindent\textbf{Declaration of generative AI and AI-assisted technologies in the manuscript preparation process}

During the preparation of this work, the author used ChatGPT (OpenAI) in order to improve the language and assist in checking proofs. After using this tool, the author reviewed and edited the content as needed and takes full responsibility for the content of the publication.


\bibliographystyle{econometrica}
\bibliography{bib-comparability}

\end{document}